\documentclass[aip,jcp,reprint]{revtex4-1}
\usepackage{graphicx}
\usepackage{amsmath}
\usepackage{bm}
\usepackage{amssymb} 
\usepackage[usenames, dvipsnames]{color}
\usepackage{cases}
\usepackage{mathtools}
 
\begin{document}
	
\title{Modified Poisson-Boltzmann theory for electrolytes confined between planar conductors}
	
\author{Alexandre P. dos Santos}
\email{alexandre.pereira@ufrgs.br}
\affiliation{Instituto de F\'isica, Universidade Federal do Rio Grande do Sul, Caixa Postal 15051, CEP 91501-970, Porto Alegre, RS, Brazil.}
	
\author{Yan Levin}
\email{levin@if.ufrgs.br}
\affiliation{Instituto de F\'isica, Universidade Federal do Rio Grande do Sul, Caixa Postal 15051, CEP 91501-970, Porto Alegre, RS, Brazil.}

\begin{abstract}
Standard Poisson-Boltzmann (PB) theory fails to describe accurately electrolytes confined between metallic electrodes because it neglects ion-wall correlation effects. In this work, we develop a modified Poisson-Boltzmann (mPB) theory for $\alpha:1$ electrolytes confined between parallel planar conductors by incorporating a position-dependent excess ion-wall interaction potential, $W_\pm(z)$, into the ionic Boltzmann factors. Calculated via a linearized Debye-H\"uckel Green's function and charging procedure that accounts for the ion-free exclusion layer adjacent to each wall, $W_\pm(z)$ captures two distinct physical contributions: the direct electrostatic attraction between an ion and its image charges induced at the metallic boundaries, and the repulsive distortion of the ion's spherically symmetric screening atmosphere caused by the impenetrable walls. To assess the accuracy and limits of validity of the resulting mPB equation, we compare its predictions against benchmark Monte Carlo (MC) simulations of confined $2:1$ electrolytes ($\alpha = 2$) performed using a Green's function method for polarizable electrodes. Across a wide range of salt concentrations, ionic radii, and surface charge densities, the mPB ionic density profiles show excellent agreement with the simulation data, quantitatively capturing both the sharp interfacial accumulation driven by image-charge attraction and the non-monotonic depletion of divalent cations away from the walls.
\end{abstract}

\maketitle

\section{Introduction}

Electrolytes confined between conducting electrodes play a central role across electrochemistry, energy storage, and nanoscale science, governing the behavior of electric double-layer capacitors~\cite{DiHo26}, batteries, nanoporous electrodes, and electrokinetic devices~\cite{Fed14,Sal16,SuTe26,ReKo24,PoCe26}. Understanding the microscopic structure of the electric double layer (EDL) in such confined geometries is essential for predicting differential capacitance, ion adsorption, and inter-electrode forces. For over a century, the standard Poisson-Boltzmann (PB) equation has served as the cornerstone mean-field framework for modeling ionic distributions near charged surfaces~\cite{Gou10,Cha13,Lev02}. By treating ions as uncorrelated point charges interacting solely with a self-consistent average electrostatic potential, standard PB theory provides a remarkably simple description that works reasonably well for dilute monovalent electrolytes near weakly charged interfaces when dielectric discontinuities are absent.

However, standard PB theory breaks down qualitatively and quantitatively in several regimes of direct relevance to electrochemical systems. First, when multivalent ions are present, electrostatic correlations become strong and mean-field approximations fail to capture charge inversion, non-monotonic density profiles, and correlation-induced attraction~\cite{Gro02,Lev02,TrSz17,DoBu26,Bu26,TeVa26}. Second, near an interface separating an electrolyte from a polarizable metal electrode, an ion induces surface polarization charges---equivalent to an infinite series of image charges---that strongly attract the ion toward the conducting boundary~\cite{Tor82,Kje84,Kje85,Naj10,Dos15,Gir17}. Standard PB theory neglects correlations between individual ions and their induced surface polarization charges and therefore fails to capture image-charge attraction. Third, even at an uncharged, non-polarizable hard wall, steric exclusion prevents surrounding counterions from entering an ion-free layer of thickness equal to the ionic radius $r_i$ adjacent to the surface~\cite{Ste24}. This geometric truncation breaks the spherical symmetry of the ion's Debye-H\"uckel screening atmosphere, giving rise to a repulsive correlation contribution analogous to the classical Onsager-Samaras effect at air-water interfaces~\cite{Ons34,Lev01,Lev09}.

Various theoretical approaches have been proposed to incorporate ionic correlations and polarization effects beyond mean-field PB theory, including integral equation theories~\cite{Kje84,Kje85,Hen00}, classical density functional theory (DFT)~\cite{Ros89,Gil02,Jia11}, variational field-theoretic formulations~\cite{Net03,Wan10,Buy13}, and modified PB equations~\cite{Out80,Bhu83,Lev01,Dos11,Adar17}. While classical DFT---particularly formulations combining fundamental measure theory (FMT)~\cite{Ros89} for hard-sphere packing with the mean spherical approximation (MSA) or hypernetted-chain (HNC) closure for electrostatic correlations~\cite{Gil02,Jia11}---can achieve a high degree of accuracy, it requires solving coupled non-local integral equations that become computationally demanding in confined slit geometries with explicit ionic exclusion layers. Variational Gaussian field theories similarly couple a modified PB equation to a self-consistent Green's function equation for the ionic self-energy, entailing substantial numerical complexity while still relying on smeared-charge representations rather than true hard spheres. A physically transparent and computationally efficient alternative is to retain the simplicity of the differential PB equation while incorporating an analytical single-ion excess self-energy $W_\pm(z)$ directly into the ionic Boltzmann factors~\cite{Lev01,Lev09,Dos11}.

In this work, we develop a modified Poisson-Boltzmann (mPB) theory for $\alpha:1$ electrolytes confined between parallel planar conductors. Extending the Green's function and charging methodology previously introduced for ions near dielectric interfaces~\cite{Lev01,imagepot}, we solve the linearized Debye-H\"uckel equation in the presence of an ion-free exclusion layer adjacent to a metallic boundary. This yields an analytical expression for the excess ion-wall potential $W_\pm(z)$ that incorporates both the attractive image-charge interaction with the polarizable electrode and the repulsive perturbation of the ionic screening atmosphere, matching the exact contact potential within the linearized theory at the distance of closest approach while decaying exponentially into the bulk of the slit. To rigorously assess the accuracy and limits of validity of the resulting mPB theory, we compare its predicted ionic concentration profiles against benchmark Monte Carlo (MC) simulations of confined $2:1$ electrolytes ($\alpha = 2$) performed using a previously developed piecewise Green's function method for polarizable electrodes~\cite{efficient}.

The remainder of this paper is organized as follows. In Sec.~\ref{sec:mpb}, we present the derivation of the excess ion-wall interaction potential $W_\pm(z)$ and formulate the mPB equation along with its grand-canonical shooting solution. In Sec.~\ref{sec:mc}, we briefly review the MC simulation methodology for ions confined between parallel conducting plates. In Sec.~\ref{sec:results}, we compare the mPB density profiles against MC simulation data for $2:1$ electrolytes ($\alpha = 2$) across various salt concentrations, surface charge densities, and ionic radii, identifying both the regime of quantitative agreement and the onset of steric deviations. Finally, we summarize our findings and conclusions in Sec.~\ref{sec:conclusions}.

\section{Modified Poisson-Boltzmann Equation}
\label{sec:mpb}

Consider a canonical system consisting of a neutral $\alpha:1$ electrolyte confined between two infinite, parallel planar conducting electrodes located at $z = -L/2$ and $z = L/2$ in a medium of uniform dielectric constant $\varepsilon$. Within a simulation cell of lateral area $L_{xy}^2$, the confined fluid contains $N_+$ multivalent cations of charge $q_+ = \alpha q$ and $N_-$ monovalent anions of charge $q_- = -q$, where $q$ is the elementary charge and $\alpha$ denotes the cation valency. Both ionic species are modeled as hard spheres of identical radius $r_i$. Due to hard-core steric exclusion, ionic centers are restricted to the accessible slab $|z| \le L/2 - r_i$, leaving an ion-free exclusion (Stern) layer of thickness $r_i$ adjacent to each electrode. Both conducting walls carry the same fixed total surface charge $Q_{\mathrm{surf}}$, corresponding to an average surface charge density $\sigma = Q_{\mathrm{surf}}/L_{xy}^2$, so that overall electroneutrality of the confined system requires $\alpha q N_+ - q N_- + 2L_{xy}^2 \sigma = 0$. For neutral electrodes ($\sigma = 0$), this reduces simply to $N_- = \alpha N_+$.

To account for electrostatic correlations beyond mean-field theory, we incorporate an excess single-ion potential of mean force (PMF), $W_\pm(z)$, into the ionic Boltzmann distributions. Physically, $W_\pm(z)$ represents the excess work required to transfer an ion from a bulk electrolyte reservoir to position $z$ inside the slit, and arises from two distinct mechanisms: (i) the direct electrostatic attraction between the ion and the induced surface polarization charges (image charges) on the polarizable metallic boundaries, and (ii) the repulsive free-energy penalty resulting from the steric distortion of the ion's spherically symmetric screening atmosphere by the impenetrable walls.

We calculate $W_\pm(z)$ by adapting the linearized Debye-H\"uckel (DH) Green's function and charging procedure developed for dielectric interfaces~\cite{Lev01,imagepot} to a metallic boundary. Consider first a single grounded planar conductor at $z' = 0$ with a test ion of charge $q_\pm$ located at $\mathbf{r} = (0, 0, z)$ with $z \ge r_i$. Because no mobile ions can penetrate the exclusion layer $0 < z' < r_i$, the Green's function $G(\mathbf{r}', \mathbf{r})$ satisfies Laplace's equation inside this ion-free region, while for $z' > r_i$ it satisfies the linearized DH equation:
\begin{equation}
\begin{dcases}
\nabla'^2 G(\mathbf{r}', \mathbf{r}) = 0 \ , & 0 < z' < r_i \ , \\
(\nabla'^2 - \kappa^2) G(\mathbf{r}', \mathbf{r}) = -\frac{4\pi q_\pm \Theta}{\varepsilon} \delta(\mathbf{r}' - \mathbf{r}) \ , & z' > r_i \ ,
\end{dcases}
\label{eq:gf_bvp}
\end{equation}
where $\kappa = \sqrt{4\pi \alpha (\alpha + 1) l_B c}$ is the inverse Debye screening length for a bulk $\alpha:1$ electrolyte of salt concentration $c$ (which will be identified with the external reservoir concentration $\rho_s$ below), and $l_B = \beta q^2 / \varepsilon$ is the Bjerrum length with $\beta = 1/k_B T$. The factor
\begin{equation}
\Theta = \frac{e^{2\kappa r_i}}{1 + 2\kappa r_i}
\end{equation}
accounts for the finite size of the ions in direct analogy with Derjaguin-Landau-Verwey-Overbeek (DLVO) theory~\cite{Lev02}. Specifically, because two ions of radius $r_i$ cannot approach closer than a center-to-center distance $2r_i$, no screening charge can enter the spherical exclusion shell of radius $2r_i$ surrounding the tagged ion. Outside this exclusion sphere ($r > 2r_i$), the bulk DH potential takes the Yukawa form $\psi_{\mathrm{DH}}(r) = q_\pm \Theta e^{-\kappa r}/(\varepsilon r)$. This expression shows that, in an effective point-ion DH description, the renormalized charge $q_\pm \Theta$ is larger in magnitude than the bare charge $q_\pm$ because screening begins only beyond a distance $2r_i$ from the tagged ion. Using the bare charge in a simple Yukawa potential would therefore underestimate the strength of the electrostatic interaction between two ions~\cite{Lev02}.

Taking a cylindrical Hankel transform in the transverse radial coordinate $\rho = \sqrt{x'^2 + y'^2}$,
\begin{equation}
G(\rho, z'; z) = \int_0^\infty \frac{k\,dk}{2\pi}\, J_0(k\rho)\, \hat{G}(k, z'; z) \ ,
\end{equation}
the solution in the ion-free layer ($0 < z' < r_i$) subject to the metallic Dirichlet boundary condition $\hat{G}(k, 0; z) = 0$ is
\begin{equation}
\hat{G}(k, z'; z) = A(k)\sinh(kz') \ ,
\end{equation}
while in the electrolyte region ($z' > r_i$) it takes the form
\begin{equation}
\hat{G}(k, z'; z) = \frac{2\pi q_\pm \Theta}{\varepsilon p} \left[ e^{-p|z' - z|} + R(k)\, e^{-p(z' + z - 2r_i)} \right] \ ,
\end{equation}
where $p = \sqrt{k^2 + \kappa^2}$. Imposing continuity of $\hat{G}$ and $\partial_{z'}\hat{G}$ across the exclusion boundary $z' = r_i$ determines the reflection amplitude
\begin{equation}
R(k) = -\frac{k + p + (k - p)e^{2kr_i}}{k - p + (k + p)e^{2kr_i}} = \frac{p\tanh(kr_i) - k}{p\tanh(kr_i) + k} \ .
\end{equation}
Notice how $R(k)$ encodes both interfacial effects: at short wavelengths ($k \gg \kappa$), $R(k) \to -e^{-2kr_i}$ recovers the attractive metallic image-charge reflection, whereas at long wavelengths ($k \ll \kappa$), $R(k) \to (\kappa r_i - 1)/(\kappa r_i + 1) > -e^{-2\kappa r_i}$ (becoming less negative than a bare conductor without an exclusion layer, and turning positive for $\kappa r_i > 1$), reflecting the repulsive free-energy cost of truncating the ion's screening cloud at the exclusion plane.

Subtracting the bulk DH self-Green's function and evaluating the induced potential at the ion's position $(\rho = 0, z' = z)$, we obtain the excess single-wall self-energy via the G\"untelberg charging process~\cite{Gun26}:
\begin{align}
W_\pm^{\mathrm{1-wall}}(z) &= \frac{1}{2} q_\pm \Theta\, G_{\mathrm{ind}}(0, z; z) \nonumber \\
&= \frac{q_\pm^2 \Theta^2}{2\varepsilon} \int_0^\infty dk\, \frac{k}{p} R(k)\, e^{-2p(z - r_i)} \ .
\label{eq:W_exact}
\end{align}
At contact with the exclusion boundary ($z = r_i$), the exponential factor in Eq.~\eqref{eq:W_exact} reduces to unity, yielding the exact contact value within the linearized theory:
\begin{equation}
W_\pm^c = -\frac{q_\pm^2 \Theta^2}{2\varepsilon} \int_0^\infty dk\, \frac{k\left[k + p + (k - p)e^{2kr_i}\right]}{p\left[k - p + (k + p)e^{2kr_i}\right]} \ ,
\label{eq:Wc}
\end{equation}
where $q_+ = \alpha q$ and $q_- = -q$ (so that $q_+^2 = \alpha^2 q^2$ and $q_-^2 = q^2$). Across the parameter range investigated in this work (where $\kappa r_i < 0.5$), the short-range image attraction dominates over the screening-cloud truncation penalty in the wavevector integral, so that $W_\pm^c < 0$. Away from contact ($z \ge r_i$), the image interaction decays over the screened round-trip distance $2(z - r_i)$ as $(r_i/z)e^{-2\kappa(z - r_i)}$. Although one could in principle evaluate the full wavevector integral for the exact two-plate geometry, doing so at every spatial step during the numerical integration of the mPB equation would be computationally slow. Retaining the analytical $(r_i/z)e^{-2\kappa(z - r_i)}$ decay profile while enforcing the exact contact amplitude $W_\pm^c$ at $z = r_i$, and summing the single-wall contributions from both conducting plates at $z = -L/2$ and $z = L/2$, yields a closed-form expression that requires evaluating the integral in Eq.~\eqref{eq:Wc} only once:
\begin{align}
W_\pm(z) &= W_\pm^c \left(\frac{r_i}{L/2 + z}\right) e^{-2\kappa(L/2 + z - r_i)} \nonumber \\
&\quad + W_\pm^c \left(\frac{r_i}{L/2 - z}\right) e^{-2\kappa(L/2 - z - r_i)} \ .
\label{eq:Wz}
\end{align}
This simple two-wall superposition approximation remains accurate whenever the slit width exceeds a few Debye screening lengths ($\kappa L \gg 1$), and would only need to be replaced by the full two-plate Green's function at very low salt concentrations where screening across the pore is weak.

Although we test our theory against canonical Monte Carlo simulations, it is more interesting and useful to formulate the modified Poisson-Boltzmann (mPB) equation in the grand canonical ensemble and subsequently match the particle number to the canonical system. Consider the confined slit in chemical and electrostatic equilibrium with an external bulk $\alpha:1$ electrolyte reservoir of salt concentration $\rho_s$, where the bulk ionic densities are $\rho_+^{\mathrm{bulk}} = \rho_s$ and $\rho_-^{\mathrm{bulk}} = \alpha\rho_s$. Taking a grounded metal electrode ($V = 0$) as the zero-potential reference, the external bulk electrolyte reservoir sits at the Galvani potential $\phi_G$. When the slit electrodes are held at an average surface charge density $\sigma$ (in particular $\sigma = 0$, where the average electric field vanishes at the wall---a condition distinct from a grounded electrode at $V = 0$, where image-induced ionic adsorption maintains a finite surface charge and non-zero interfacial electric field even in the wide-pore limit $L \to \infty$), the bulk reservoir remains at $\phi_G$ while the electrostatic potential of the electrodes takes the value $V = \phi(\pm L/2)$. Inside the slit, the electrochemical potential of each ionic species at position $z$ is
\begin{equation}
\mu_\pm(z) = \mu_\pm^0 + k_B T \ln\!\left[\Lambda_\pm^3 \rho_\pm(z)\right] + q_\pm \phi(z) + W_\pm(z) \ ,
\end{equation}
where $\mu_\pm^0$ and $\Lambda_\pm$ denote the standard chemical potential and thermal de Broglie wavelength, respectively. In the bulk reservoir, where $W_\pm \to 0$ and $\phi \to \phi_G$, the electrochemical potential is
\begin{equation}
\mu_\pm^{\mathrm{res}} = \mu_\pm^0 + k_B T \ln\!\left(\Lambda_\pm^3 \rho_\pm^{\mathrm{bulk}}\right) + q_\pm \phi_G \ .
\end{equation}
Equating $\mu_\pm(z) = \mu_\pm^{\mathrm{res}}$ yields the modified Boltzmann distributions inside the ion-accessible region $|z| \le L/2 - r_i$:
\begin{align}
\rho_+(z) &= \rho_s\, e^{-\alpha\beta q[\phi(z) - \phi_G] - \beta W_+(z)} \ , \nonumber \\
\rho_-(z) &= \alpha\rho_s\, e^{\beta q[\phi(z) - \phi_G] - \beta W_-(z)} \ ,
\label{eq:boltzmann}
\end{align}
with $\rho_\pm(z) = 0$ inside the exclusion layers $L/2 - r_i < |z| < L/2$, and with $\kappa = \sqrt{4\pi \alpha (\alpha + 1) l_B \rho_s}$ in Eqs.~\eqref{eq:Wc} and~\eqref{eq:Wz}. The mean electrostatic potential $\phi(z)$ satisfies Poisson's equation,
\begin{equation}
\frac{d^2\phi(z)}{dz^2} = -\frac{4\pi q}{\varepsilon} \left[ \alpha\rho_+(z) - \rho_-(z) \right]
\label{eq:pb}
\end{equation}
for $|z| \le L/2 - r_i$, while $d^2\phi(z)/dz^2 = 0$ across the charge-free exclusion layers.

By reflection symmetry about the midplane, the electric field vanishes at the center of the pore, $\phi'(0) = 0$. In the wide-pore limit ($L \to \infty$), the midplane recovers bulk electroneutrality and its potential approaches the reservoir value $\phi_G$, whereas for finite $L$ double-layer overlap induces a finite deviation $\delta\phi(0) \equiv \phi(0) - \phi_G$ that acts as a Donnan potential between the confined pore and the external bulk reservoir---arising not only when the walls are charged ($\sigma \neq 0$), but even for neutral electrodes ($\sigma = 0$) due to the asymmetric image-charge adsorption of multivalent cations at the metal boundaries. Introducing the shifted potential $\delta\phi(z) \equiv \phi(z) - \phi_G$ eliminates the bulk potential $\phi_G$ from Eqs.~\eqref{eq:boltzmann} and~\eqref{eq:pb}. Because steric exclusion from the Stern layers ($|z| > L/2 - r_i$), image-charge adsorption at the electrodes, and diffuse-layer accumulation (for $\sigma \neq 0$) cause the equilibrium reservoir concentration $\rho_s$ to differ from the canonical average cation concentration $N_+/(L_{xy}^2 L)$ inside the simulation box, we solve the mPB equation using a nested two-loop procedure:
\begin{enumerate}
\item \textit{Inner shooting loop (for a trial $\rho_s$):} Given a trial reservoir concentration $\rho_s$, we evaluate $\kappa = \sqrt{4\pi \alpha (\alpha + 1) l_B \rho_s}$ and the ion-wall potential $W_\pm(z)$ from Eqs.~\eqref{eq:Wc} and~\eqref{eq:Wz}. We then use the midplane Donnan potential $\delta\phi(0)$ as the shooting parameter and integrate Eq.~\eqref{eq:pb} for $\delta\phi(z)$ from $z = 0$ to $z = L/2 - r_i$ using the fourth-order Runge-Kutta algorithm. Because the exclusion layer $L/2 - r_i < z < L/2$ contains no mobile charges, the electric field $E_z(z) = -\phi'(z)$ is constant across it; Gauss's law at the conducting interface $z = L/2$ (where $E_z = 0$ inside the metal) therefore imposes
\begin{equation}
\phi'\!\left(\frac{L}{2}\right) = \phi'\!\left(\frac{L}{2} - r_i\right) = \frac{4\pi \sigma}{\varepsilon} \ ,
\label{eq:bc_wall}
\end{equation}
which reduces to $\phi'(L/2) = 0$ for neutral metal walls ($\sigma = 0$). The Donnan potential $\delta\phi(0)$ is iteratively adjusted until Eq.~\eqref{eq:bc_wall} is satisfied, which also determines the electrode potential relative to the bulk electrolyte reservoir,
\begin{equation}
V - \phi_G = \delta\phi\!\left(\frac{L}{2}\right) = \delta\phi\!\left(\frac{L}{2} - r_i\right) + \frac{4\pi\sigma}{\varepsilon}r_i \ .
\label{eq:electrode_V}
\end{equation}
\item \textit{Outer loop (canonical particle-number matching):} Using the converged cation concentration profile $\rho_+(z)$ from the inner loop, we compute the total number of cations inside the slit and iteratively adjust the external reservoir concentration $\rho_s$ until it matches the fixed cation number $N_+$ of the canonical simulation cell:
\begin{equation}
L_{xy}^2 \int_{-L/2 + r_i}^{L/2 - r_i} \rho_+(z)\,dz = N_+ \ .
\label{eq:canonical_match}
\end{equation}
\end{enumerate}
Once both loops converge, Gauss's law together with the boundary condition in Eq.~\eqref{eq:bc_wall} guarantees that the net ionic charge inside the slit exactly compensates the surface charge $2\sigma L_{xy}^2$ on the two electrodes. Overall electroneutrality is thus satisfied automatically, ensuring that the integrated anion count reproduces $N_- = \alpha N_+ + 2L_{xy}^2\sigma/q$ (and hence $N_- = \alpha N_+$ for neutral electrodes).

\section{Monte Carlo Simulations}
\label{sec:mc}

To test the accuracy of our mPB theory, we perform canonical ($NVT$) Monte Carlo (MC) simulations of an $\alpha:1$ electrolyte confined between two infinite, parallel planar conducting electrodes located at $z = -L/2$ and $z = L/2$ in a dielectric continuum of permittivity $\varepsilon$. The simulation box has lateral dimensions $L_{xy} \times L_{xy}$ with periodic boundary conditions applied along the $x$ and $y$ directions. Inside the box, there are $N_+$ multivalent cations of charge $q_+ = \alpha q$ and $N_-$ monovalent anions of charge $q_- = -q$, all modeled as hard spheres of radius $r_i$. Hard-core steric overlaps between any two ions ($r_{ij} < 2r_i$) and between ions and the conducting walls ($|z_i| > L/2 - r_i$) are strictly forbidden. Both metallic electrodes carry the same fixed total surface charge $Q_{\mathrm{surf}}$, corresponding to an average surface charge density $\sigma = Q_{\mathrm{surf}}/L_{xy}^2$ on each plate, so that global electroneutrality of the simulation cell requires
\begin{equation}
\sum_{i=1}^{N} q_i = -2 Q_{\mathrm{surf}} = -2\sigma L_{xy}^2 \ ,
\label{eq:mc_neutrality}
\end{equation}
where $N = N_+ + N_-$ is the total number of mobile ions.

The electrostatic potential at $(x, y, z)$ generated by an ion of charge $q_i$ located at $(x_i, y_i, z_i)$ between two grounded conducting planes at $z = \pm L/2$ is given by the piecewise Green's function~\cite{efficient}
\begin{equation}
G(\rho, z, z_i) =
\begin{dcases}
G_<^{\mathrm{ap}}(\rho, z, z_i) \ , & \text{if } \tilde{\rho} \le 0.8 \ , \\
G_>(\rho, z, z_i) \ , & \text{if } \tilde{\rho} > 0.8 \ ,
\end{dcases}
\end{equation}
where $\rho = \sqrt{(x - x_i)^2 + (y - y_i)^2}$ is the lateral distance and the tilde denotes coordinates scaled by the slit width $L$ (e.g., $\tilde{\rho} = \rho/L$ and $\tilde{z} = z/L$). For large lateral separations ($\tilde{\rho} > 0.8$), the Green's function is dominated by the leading term of its transverse Fourier-Bessel expansion,
\begin{align}
G_>(\rho, z, z_i) &= \left(\frac{4 q_i}{\varepsilon L}\right) K_0(\pi \tilde{\rho}) \nonumber \\
&\quad \times \sin\!\left[\pi\!\left(\tilde{z} + \frac{1}{2}\right)\right] \sin\!\left[\pi\!\left(\tilde{z}_i + \frac{1}{2}\right)\right] \ ,
\label{eq:bessel}
\end{align}
where $K_0(x)$ is the modified Bessel function of the second kind of order zero. For shorter lateral separations ($\tilde{\rho} \le 0.8$), subtracting the bare Coulomb interaction and the two nearest image charges analytically leaves a smooth remainder that is accurately represented by the fourth-order polynomial expansion~\cite{efficient}
\begin{align}
G_<^{\mathrm{ap}}(\rho, z, z_i) &= \left(\frac{q_i}{\varepsilon L}\right) \bigg[ (a_0 + b_0 \tilde{\rho}^2 + c_0 \tilde{\rho}^4) \nonumber \\
&\quad + (a_1 + b_1 \tilde{\rho}^2 + c_1 \tilde{\rho}^4)(\tilde{z} + \tilde{z}_i)^2 \nonumber \\
&\quad + (a_2 + b_2 \tilde{\rho}^2 + c_2 \tilde{\rho}^4)(\tilde{z} + \tilde{z}_i)^4 \nonumber \\
&\quad + (a_3 + b_3 \tilde{\rho}^2 + c_3 \tilde{\rho}^4)(\tilde{z} - \tilde{z}_i)^2 \nonumber \\
&\quad + (a_4 + b_4 \tilde{\rho}^2 + c_4 \tilde{\rho}^4)(\tilde{z} - \tilde{z}_i)^4 \nonumber \\
&\quad + \frac{1}{\sqrt{\tilde{\rho}^2 + \tilde{u}^2}} - \frac{1}{\sqrt{\tilde{\rho}^2 + (1 - \tilde{w})^2}} \nonumber \\
&\quad - \frac{1}{\sqrt{\tilde{\rho}^2 + (1 + \tilde{w})^2}} \bigg] \ ,
\label{eq:exp}
\end{align}
where $u = |z - z_i|$ and $w = z + z_i$, and the expansion coefficients are listed in Tab.~\ref{tab:coefficients}. In practice, for moderate Bjerrum lengths, choosing a lateral box dimension $L_{xy} \ge 1.6 L$ ensures that interactions with periodic replicas outside the primary minimum-image cell are exponentially negligible, allowing the standard minimum-image convention to be applied along $x$ and $y$ (using $G_<^{\mathrm{ap}}$ for $\tilde{\rho} \le 0.8$ and $G_>$ for $\tilde{\rho} > 0.8$). Specifically, throughout this work we set $L = 50$~\AA\ and $L_{xy} \ge 80$~\AA.

\begin{table}[h]
\centering
\caption{Expansion coefficients entering Eq.~\eqref{eq:exp}. Here $\gamma_{e}$ is the Euler-Mascheroni constant, $\psi(n,x)$ is the polygamma function, and $\zeta(n)$ is the Riemann zeta function.}
\renewcommand{\arraystretch}{1.4}
\begin{tabular}{l|l|l}
    $a_0=\gamma_{e}+\psi(0,\frac{3}{2})$ &
    $b_0=\frac{3\zeta(3)}{4}-1$ &
    $c_0=\frac{3}{4}-\frac{45\zeta(5)}{64}$ \\
    \hline
    $a_1=\frac{\psi(2,\frac{3}{2})}{8}$ & 
    $b_1=\frac{93\zeta(5)}{16}-6$ &
    $c_1=\frac{45}{4}-\frac{5715\zeta(7)}{512}$ \\ 
    \hline
    $a_2=\frac{\psi(4,\frac{3}{2})}{384}$ & 
    $b_2=-15+\frac{1905 \zeta(7)}{128}$ &
    $c_2=\frac{105}{2}-\frac{53655 \zeta(9)}{1024}$ \\ 
    \hline
    $a_3=\frac{\zeta(3)}{4}$ &
    $b_3=-\frac{3\zeta(5)}{16}$ & 
    $c_3=\frac{45\zeta(7)}{512}$ \\ 
    \hline
    $a_4=\frac{\zeta(5)}{16}$ &
    $b_4=-\frac{15\zeta(7)}{128}$ & 
    $c_4=\frac{105\zeta(9)}{1024}$ \\ 
\end{tabular}
\label{tab:coefficients}
\end{table}

Because the Green's function $G(\rho, z, z_i)$ satisfies grounded Dirichlet boundary conditions ($\phi(\pm L/2) = 0$), evaluating the pairwise and self-image sums alone yields the electrostatic energy $U_{\mathrm{ground}}$ of the grounded ensemble, in which the electrodes carry induced charges
\begin{eqnarray}
Q_{1,\mathrm{ground}} &=& -\sum_{i=1}^{N} q_i \left(\frac{1}{2} - \tilde{z}_i\right) \ , \nonumber \\
Q_{2,\mathrm{ground}} &=& -\sum_{i=1}^{N} q_i \left(\frac{1}{2} + \tilde{z}_i\right)
\end{eqnarray}
on the left ($z = -L/2$) and right ($z = +L/2$) plates, respectively, as dictated by Green's reciprocal theorem. To transition from this grounded reference state to the physical constant-charge ensemble where each plate holds a fixed total charge $Q_{\mathrm{surf}}$, we must add correction charges $\Delta Q_1 = Q_{\mathrm{surf}} - Q_{1,\mathrm{ground}}$ and $\Delta Q_2 = Q_{\mathrm{surf}} - Q_{2,\mathrm{ground}}$ to the two electrodes while keeping all discrete ionic coordinates fixed. Using the global electroneutrality condition $Q_{\mathrm{surf}} = -\frac{1}{2}\sum_{i=1}^N q_i$, the net-charge sums cancel identically and we obtain
\begin{equation}
\Delta Q_1 = -\Delta Q_2 = -\sum_{i=1}^{N} q_i \tilde{z}_i \ .
\end{equation}
Since $\Delta Q_2 = -\Delta Q_1$, this equal and opposite charge transfer corresponds to charging a parallel-plate capacitor of area $L_{xy}^2$, separation $L$, dielectric constant $\varepsilon$, and capacitance $C_0 = \varepsilon L_{xy}^2 / (4\pi L)$ from $0$ to $\Delta Q_1$. Integrating the charging work $\int_0^{\Delta Q_1} (Q'/C_0)\,dQ' = (\Delta Q_1)^2 / (2C_0)$ and adding it to $U_{\mathrm{ground}}$ yields the exact total electrostatic energy in the constant-charge ensemble~\cite{efficient}:
\begin{equation}
U = \frac{1}{2}\sum_{i=1}^{N} \sum_{j=1}^{N} q_j G(\rho_{ij}, z_j, z_i) + \frac{2\pi L}{\varepsilon L_{xy}^2}\left(\sum_{i=1}^N q_i \tilde{z}_i \right)^2 \ ,
\label{eq:U_mc}
\end{equation}
where $\rho_{ij} = \sqrt{(x_j - x_i)^2 + (y_j - y_i)^2}$ and the bare self-Coulomb term $1/\sqrt{\tilde{\rho}_{ii}^2 + \tilde{u}_{ii}^2}$ is excluded from the $i = j$ self-image terms. Note that because the coordinate origin is placed at the midplane $z = 0$, the explicit dependence on $Q_{\mathrm{surf}}$ cancels out of the macroscopic dipole correction and enters solely through the electroneutrality constraint in Eq.~\eqref{eq:mc_neutrality}.

The MC simulations are carried out in the $NVT$ ensemble using single-ion trial displacements accepted according to the Metropolis criterion, $P = \min[1, e^{-\beta \Delta U}]$, where $\Delta U$ is the change in electrostatic energy associated with the move, and any move resulting in a hard-core overlap is automatically rejected. Each simulation is equilibrated for $1 \times 10^6$ MC steps, followed by a production run of $1 \times 10^9$ MC steps in which $1 \times 10^5$ configurations are sampled every $1 \times 10^4$ steps to compute the equilibrium ionic density profiles $\rho_\pm(z)$.

\section{Results}
\label{sec:results}

To benchmark the predictive accuracy of the mPB theory, we consider the specific case of a confined $2:1$ aqueous electrolyte ($\alpha = 2$) at room temperature and compare our calculated ionic concentration profiles $\rho_\pm(z)$ (in molar units, M) against canonical MC simulation results, setting the Bjerrum length to $l_B = 7.2$~\AA\ and the slit width to $L = 50$~\AA. By reflection symmetry across the midplane $z = 0$, we display the profiles over the half-slit $z \in [0, L/2]$, where the right conducting wall sits at $z = 25$~\AA\ and the distance of closest approach is $z = L/2 - r_i$.

\begin{figure}[t]
\centering
\includegraphics[width=0.45\textwidth]{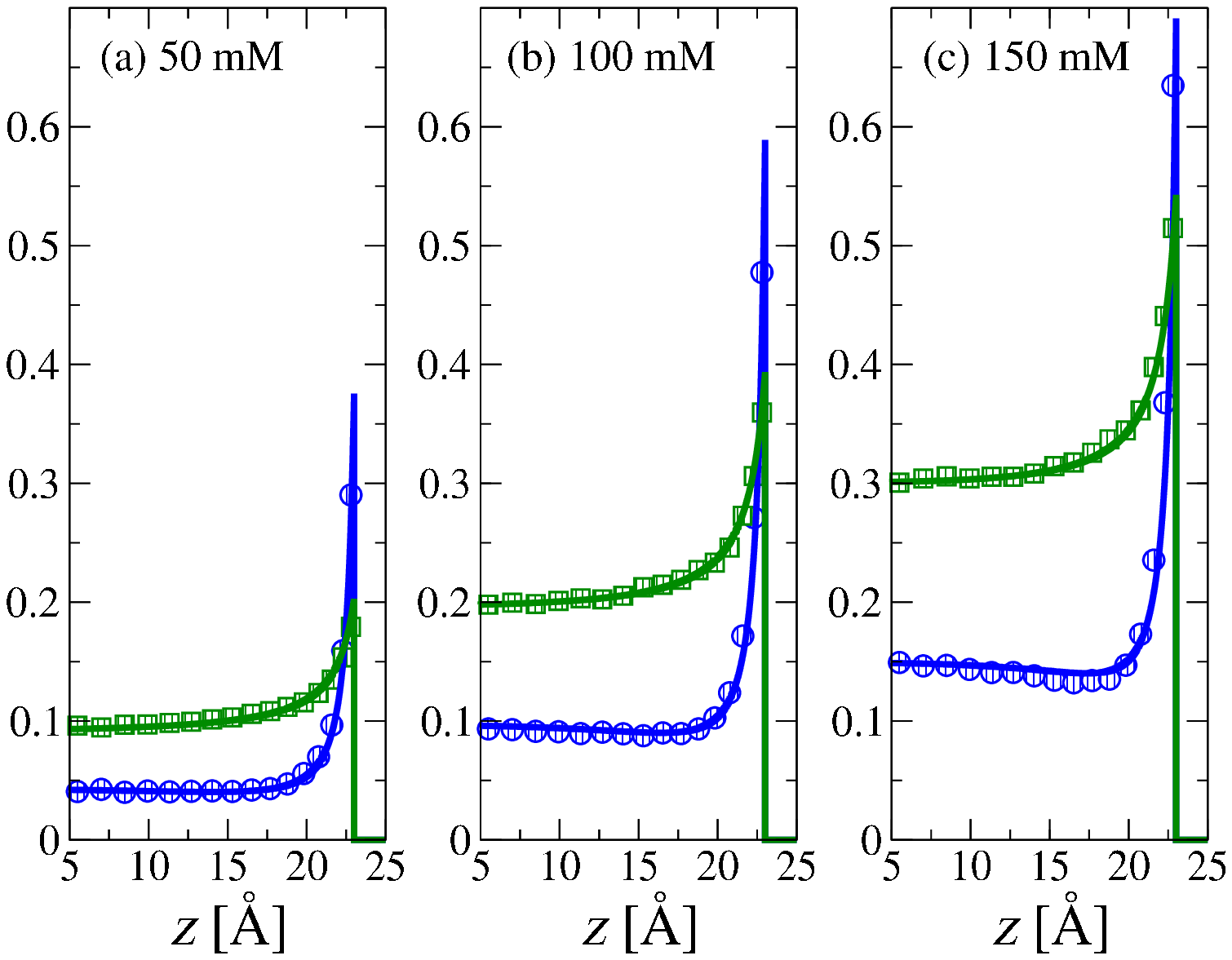}
\caption{Ionic concentration profiles (in M) for divalent cations (blue symbols/curves) and monovalent anions (green symbols/curves) confined between neutral planar conductors ($\sigma = 0$) for a $2:1$ electrolyte ($\alpha = 2$) with ionic radius $r_i = 2$~\AA\ and salt concentrations (a) $50$~mM, (b) $100$~mM, and (c) $150$~mM. Symbols denote canonical MC simulation results, and solid lines represent the mPB predictions.}
\label{fig:sigma0_r2}
\end{figure}

We first examine ions of radius $r_i = 2$~\AA\ (contact plane at $z = 23$~\AA) across three nominal salt concentrations ($50$~mM, $100$~mM, and $150$~mM) and three surface charge densities ($\sigma = 0$, $-0.01$~C/m$^2$, and $+0.01$~C/m$^2$). Fig.~\ref{fig:sigma0_r2} presents the concentration profiles for uncharged conducting plates ($\sigma = 0$). Whereas standard mean-field PB theory predicts completely flat, uniform concentration profiles throughout the slit for neutral walls, both the MC data and the mPB theory reveal pronounced interfacial structuring driven by image-charge interactions. Because the image-charge self-energy scales quadratically with ionic valence ($W_\pm^c \propto q_\pm^2$), divalent cations experience a fourfold larger image-charge self-energy in magnitude (and thus stronger attraction toward the metal surface) than monovalent anions. Consequently, divalent cations accumulate sharply at the contact plane $z = 23$~\AA, forming a positively charged interfacial layer that electrostatically repels cations in the adjacent region ($z \approx 17$--$20$~\AA) and produces a distinct non-monotonic depletion dip before the profiles relax to their flat bulk-like plateaus near the center of the pore. Remarkably, the mPB equation quantitatively reproduces both the sharp contact peaks and the non-monotonic cation depletion across all three concentrations.

\begin{figure}[t]
\centering
\includegraphics[width=0.45\textwidth]{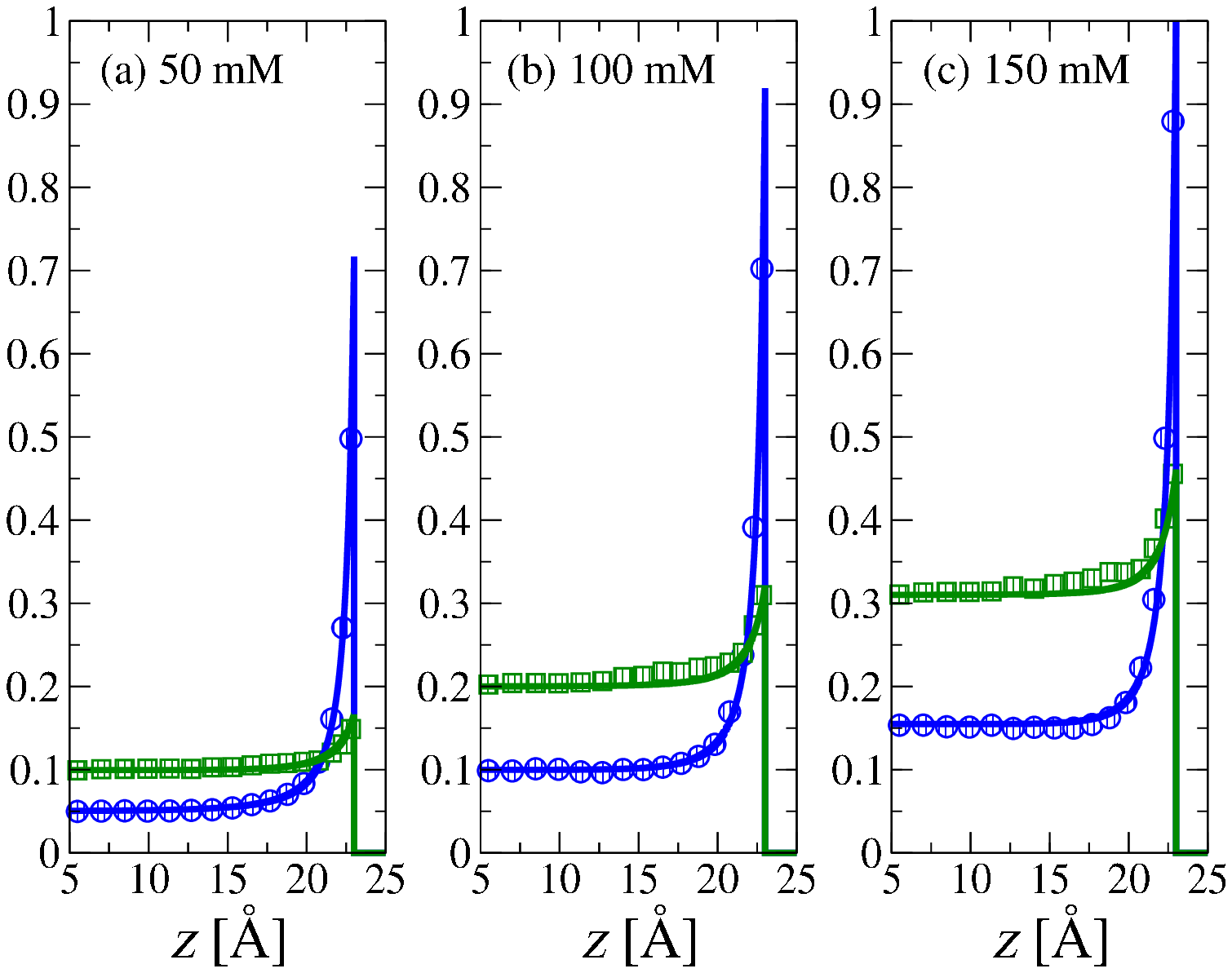}
\caption{Same as Fig.~\ref{fig:sigma0_r2}, but for negatively charged conductors with surface charge density $\sigma = -0.01$~C/m$^2$.}
\label{fig:signeg_r2}
\end{figure}

Fig.~\ref{fig:signeg_r2} illustrates the case of negatively charged electrodes with $\sigma = -0.01$~C/m$^2$. Here, the direct electrostatic attraction of the negatively charged walls reinforces the image-charge attraction for divalent cations, driving a strong interfacial buildup of $\rho_+(z)$ near $z = 23$~\AA. At the same time, although monovalent anions are electrostatically repelled from the negatively charged surface across the diffuse layer, the short-range image attraction still induces a slight upturn in $\rho_-(z)$ immediately adjacent to the contact plane, particularly at $100$~mM and $150$~mM. Again, the mPB curves track the MC simulation profiles with high quantitative precision.

\begin{figure}[t]
\centering
\includegraphics[width=0.45\textwidth]{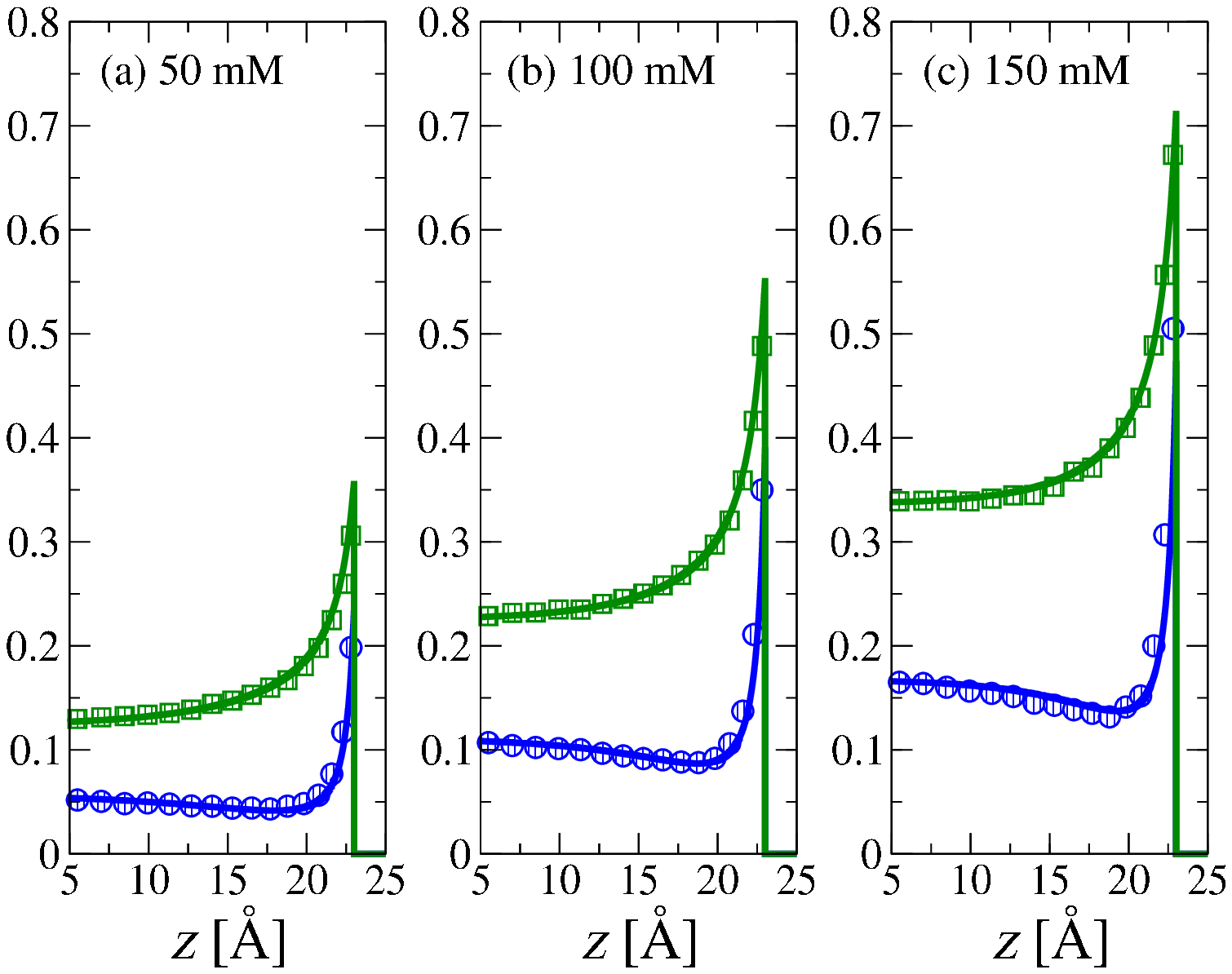}
\caption{Same as Fig.~\ref{fig:sigma0_r2}, but for positively charged conductors with surface charge density $\sigma = +0.01$~C/m$^2$.}
\label{fig:sigpos_r2}
\end{figure}

In Fig.~\ref{fig:sigpos_r2}, the surface charge density is reversed to $\sigma = +0.01$~C/m$^2$. This regime provides a stringent test of the competition between mean-field electrostatics and interfacial polarization: divalent cations are repelled from the positively charged electrode across the diffuse layer ($z \approx 15$--$20$~\AA), yet within a few angstroms of the contact plane ($z = 23$~\AA) the attractive image-charge interaction overcomes the mean-field Coulomb repulsion, generating a sharp, narrow cation adsorption spike right at the boundary alongside the expected accumulation of monovalent anions. The mPB theory captures this delicate balance and matches the MC results across the entire slit width.

\begin{figure}[t]
\centering
\includegraphics[width=0.45\textwidth]{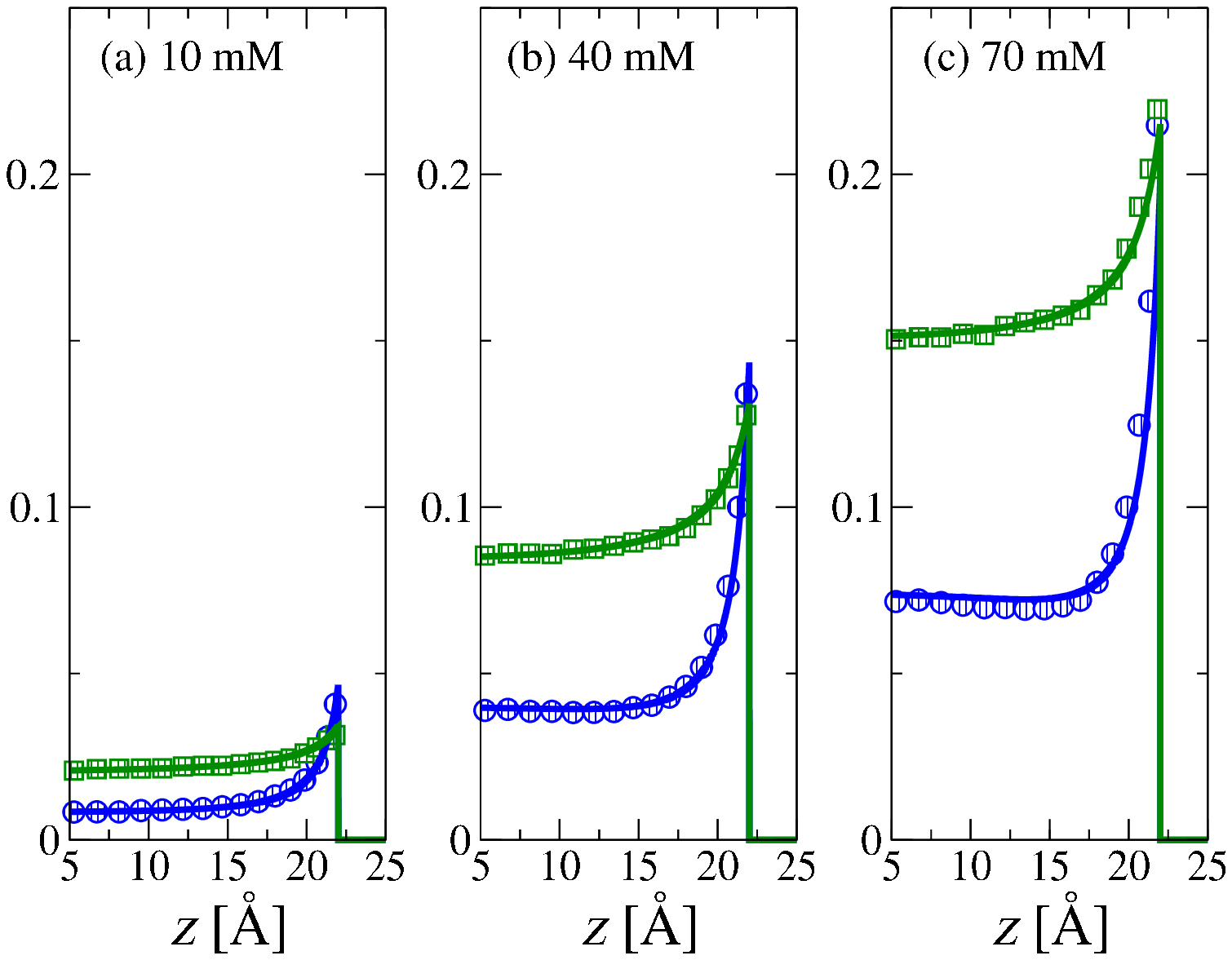}
\caption{Ionic concentration profiles (in M) for divalent cations (blue symbols/curves) and monovalent anions (green symbols/curves) confined between neutral planar conductors ($\sigma = 0$) for a $2:1$ electrolyte ($\alpha = 2$) with ionic radius $r_i = 3$~\AA\ and salt concentrations (a) $10$~mM, (b) $40$~mM, and (c) $70$~mM. Symbols denote canonical MC simulation results, and solid lines represent the mPB predictions.}
\label{fig:sigma0_r3}
\end{figure}

\begin{figure}[t]
\centering
\includegraphics[width=0.45\textwidth]{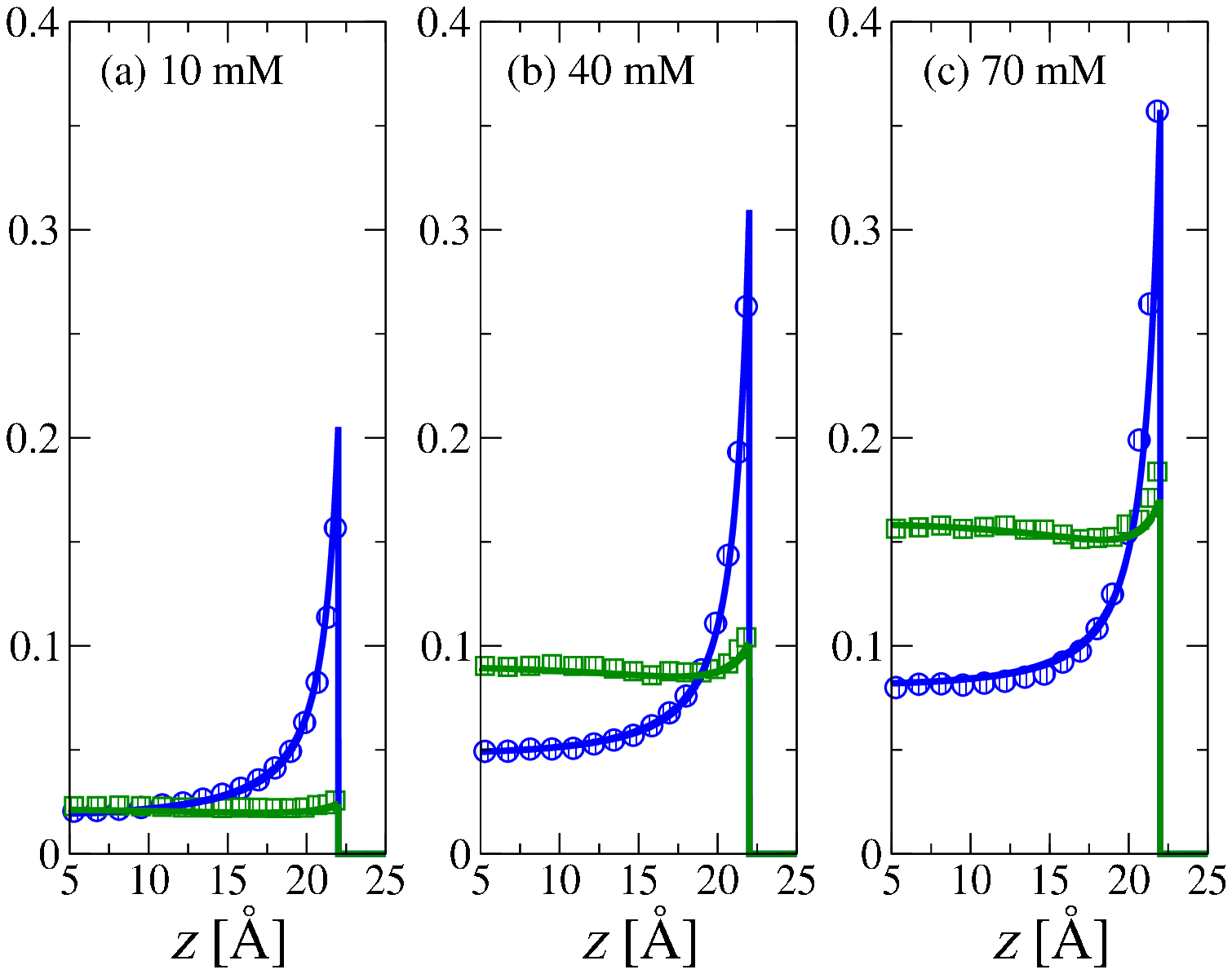}
\caption{Same as Fig.~\ref{fig:sigma0_r3}, but for negatively charged conductors with surface charge density $\sigma = -0.01$~C/m$^2$.}
\label{fig:signeg_r3}
\end{figure}

\begin{figure}[t]
\centering
\includegraphics[width=0.45\textwidth]{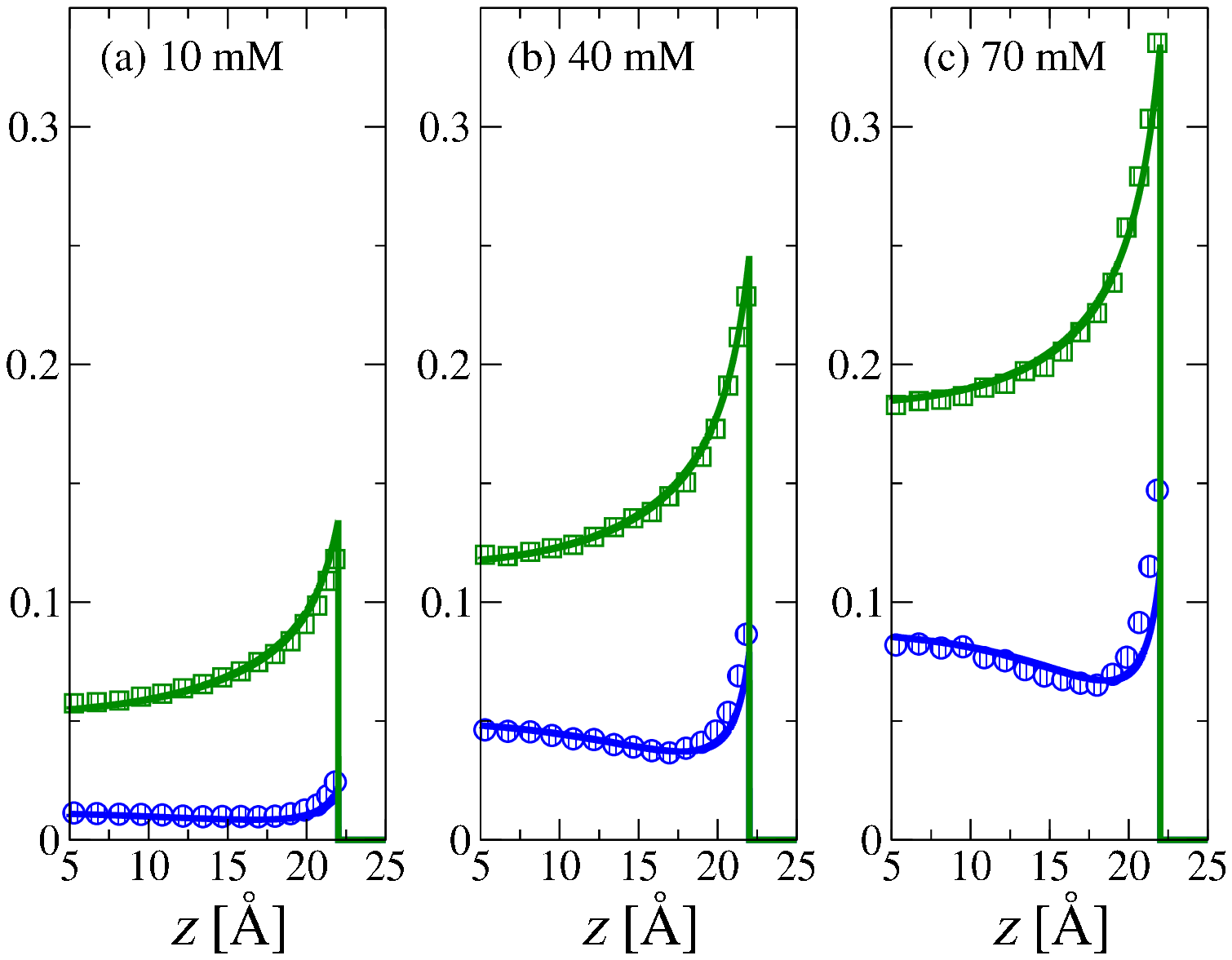}
\caption{Same as Fig.~\ref{fig:sigma0_r3}, but for positively charged conductors with surface charge density $\sigma = +0.01$~C/m$^2$.}
\label{fig:sigpos_r3}
\end{figure}

To investigate the role of larger excluded-volume effects, we next consider ions of radius $r_i = 3$~\AA\ (contact plane at $z = 22$~\AA) at salt concentrations of $10$~mM, $40$~mM, and $70$~mM for $\sigma = 0$, $-0.01$~C/m$^2$, and $+0.01$~C/m$^2$, shown in Figs.~\ref{fig:sigma0_r3}--\ref{fig:sigpos_r3}. Increasing the ionic radius shifts the distance of closest approach further from the metallic image plane, moderating the magnitude of the contact potential $W_\pm^c$, while simultaneously enhancing steric packing correlations in the interfacial layer. Even with this larger ionic radius, the mPB theory remains in very good quantitative agreement with the MC simulations across all three surface charges and concentrations. At substantially higher bulk concentrations and larger surface charge densities, however, many-body hard-sphere packing correlations and strong-coupling electrostatic effects---which are neglected in the single-ion PMF approximation and local ideal-gas entropy functional---become prominent, marking the limits of validity of the mPB approach.

\section{Conclusions}
\label{sec:conclusions}

In this work, we have developed a modified Poisson-Boltzmann (mPB) theory to describe $\alpha:1$ electrolytes confined between parallel planar conducting electrodes. By solving the linearized Debye-H\"uckel Green's function in the presence of an ion-free Stern exclusion layer adjacent to a metallic boundary and applying the G\"untelberg charging process, we derived an analytical excess ion-wall potential of mean force, $W_\pm(z)$. This potential simultaneously incorporates the short-range electrostatic attraction between an ion and its induced image charges on the polarizable metal walls and the repulsive distortion of the ion's spherical screening atmosphere caused by steric exclusion. Formulating the mPB equation in the grand canonical ensemble relative to a bulk reservoir at the Galvani potential and solving it via a shooting method matched to the canonical ion count provides a computationally efficient framework that preserves the simplicity of a differential equation.

Comparisons against benchmark Monte Carlo simulations of confined $2:1$ electrolytes ($\alpha = 2$) demonstrate that the mPB theory achieves quantitative accuracy across a range of salt concentrations, surface charge densities ($\sigma = 0$ and $\pm 0.01$~C/m$^2$), and ionic radii ($r_i = 2$ and $3$~\AA). In particular, the theory accurately captures the strong interfacial accumulation of divalent cations at neutral and negatively charged electrodes, the non-monotonic cation depletion layer away from the walls, and the sharp image-induced cation adsorption spike even at positively charged electrodes. A key ingredient underlying this quantitative agreement is the finite-size renormalization of the bare ionic charge by the factor $\Theta = e^{2\kappa r_i}/(1 + 2\kappa r_i)$ in the linearized Green's function; omitting this DLVO-type exclusion shell correction degrades the accuracy of the contact self-energy $W_\pm^c$ and leads to significantly worse agreement with the simulation profiles.

At substantially higher salt concentrations, larger surface charge densities, or larger ionic radii, many-body hard-sphere packing and strong inter-ionic correlations become important, marking the limits of validity of a local single-ion PMF approach. Likewise, the theory breaks down in low-dielectric solvents (corresponding to large Bjerrum lengths $l_B$), where strong electrostatic attractions between oppositely charged ions drive the formation of Bjerrum pairs and higher-order ionic clusters (which may be charged or neutral in asymmetric electrolytes)~\cite{Fis93,Lev02,Dos10,Adar17} that cannot be captured without explicitly accounting for ionic association, for instance via mass-action cluster equilibria~\cite{Dos10}. In principle, the theory can also be systematically improved in the high-density regime by incorporating hard-sphere excluded-volume interactions via fundamental measure theory (FMT)~\cite{Ros89} within classical density functional theory, alongside bulk electrostatic correlations treated through the hypernetted-chain (HNC) or mean spherical approximation (MSA), following the framework developed for confined electrolytes in Ref.~\cite{Col16}. However, how to consistently incorporate metallic polarization and image-charge interactions within such non-local DFT and integral-equation formulations remains an open theoretical challenge.

\begin{acknowledgments}
		This work was partially supported by CNPq.
	\end{acknowledgments}

\section*{Author Declarations}

\subsection*{Conflict of Interest}
The authors have no conflicts to disclose.

\section*{Data Availability}
The data that support the findings of this study are available within the article.

\end{document}